\RequirePackage{fix-cm}
\documentclass[11pt,a4paper]{article}
\usepackage[margin=24.5mm,top=26mm,bottom=22mm,headheight=15pt,headsep=6mm,footskip=11mm]{geometry}
\usepackage[T1]{fontenc}
\usepackage[utf8]{inputenc}
\usepackage{amsmath,amsthm,mathtools}
\usepackage{newtxtext,newtxmath}
\usepackage{microtype,booktabs,tabularx,array,xcolor,fancyhdr,titlesec,cite}\usepackage{needspace,etoolbox}
\usepackage[font=small,labelfont=bf,labelsep=period,skip=6pt]{caption}
\definecolor{ink}{HTML}{174969}
\usepackage[colorlinks=true,citecolor=ink,linkcolor=ink,urlcolor=ink,bookmarksnumbered=true]{hyperref}
\hypersetup{pdftitle={The Power of PPT in Quantum de Finetti Theorems},
pdfauthor={Julius A. Zeiss and Mario Berta},pdfsubject={Announcement of results},
pdfkeywords={quantum de Finetti theorem, separability, symmetric extensions, positive partial transpose}}
\newcommand{\papertitle}{The Power of PPT in Quantum de Finetti Theorems}
\titleformat{\section}{\large\bfseries}{\thesection}{.75em}{}
\titleformat{\subsection}{\normalsize\bfseries}{\thesubsection}{.7em}{}
\titlespacing*{\section}{0pt}{12pt}{6pt}
\titlespacing*{\subsection}{0pt}{10pt}{5pt}
\newtheoremstyle{announce}{8pt}{6pt}{\itshape}{}{\bfseries}{.}{.6em}
{\thmname{#1}\thmnumber{ #2}\thmnote{ \normalfont\bfseries(#3)}}
\theoremstyle{announce}
\newtheorem{theorem}{Theorem}
\newtheorem{proposition}{Proposition}
\newtheorem{corollary}{Corollary}
\newcolumntype{Y}{>{\raggedright\arraybackslash}X}
\newcommand{\lead}[1]{\par\addvspace{.4\baselineskip}\noindent\textit{#1.}\enspace}
\newcommand{\full}[2]{\href{https://hexagonmath.org/pdf/2612.00375v2\#page=#1}{#2}}
\newcommand{\ax}[1]{\href{https://arxiv.org/abs/#1}{arXiv:#1}}
\newcommand{\C}{\mathbb C}

\newcommand{\E}{\mathbb E}
\newcommand{\D}{\mathcal D}
\newcommand{\de}{\mathrm d}
\newcommand{\norm}[1]{\lVert#1\rVert}
\newcommand{\ket}[1]{\lvert#1\rangle}
\newcommand{\bra}[1]{\langle#1\rvert}
\newcommand{\proj}[1]{\lvert#1\rangle\langle#1\rvert}
\newcommand{\av}[1]{\langle#1\rangle}
\newcommand{\mix}{\int \sigma_A\otimes\tau_B\,\de\mu(\sigma,\tau)}
\newcommand{\err}{\left\|\rho_{AB}-\mix\right\|_1}
\newcommand{\ppt}{\mathrm{PPT}}

\newcommand{\Pdim}{\mathsf P}
\DeclareMathOperator{\Tr}{Tr}
\DeclareMathOperator{\Sep}{SEP}
\DeclareMathOperator{\Ext}{EXT}
\DeclareMathOperator{\BExt}{BEXT}
\DeclareMathOperator{\Sym}{Sym}
\DeclareMathOperator{\dist}{dist}
\newcommand{\op}{\mathrm{op}}
\newcommand{\T}{\mathsf T}
\BeforeBeginEnvironment{theorem}{\begin{samepage}}
\AfterEndEnvironment{theorem}{\end{samepage}\addpenalty{-51}}
\BeforeBeginEnvironment{proposition}{\begin{samepage}}
\AfterEndEnvironment{proposition}{\end{samepage}\addpenalty{-51}}
\BeforeBeginEnvironment{corollary}{\begin{samepage}}
\AfterEndEnvironment{corollary}{\end{samepage}\addpenalty{-51}}
\begin{document}
\setlength{\abovedisplayskip}{6pt}
\setlength{\belowdisplayskip}{6pt}
\setlength{\abovedisplayshortskip}{3pt}
\setlength{\belowdisplayshortskip}{4pt}
\thispagestyle{empty}
{\centering
{\fontsize{19.4}{22}\selectfont\bfseries \papertitle\par}
\vspace{6pt}
{\large\renewcommand{\thefootnote}{\fnsymbol{footnote}}%
Julius A. Zeiss\footnote[1]{Corresponding author.\enspace \href{mailto:jzeiss@physik.rwth-aachen.de}{jzeiss@physik.rwth-aachen.de}.}\quad and\quad Mario Berta\par}
\vspace{4pt}
{\small Institute for Quantum Information, RWTH Aachen University, Germany\par}
\vspace{5pt}
{\small 15 December 2026\par}
}
\vspace{9pt}
\noindent{\small\textbf{Abstract.} We determine the optimal convergence rates of symmetric extension tests for bipartite quantum separability with and without positive partial transpose (PPT) constraints by establishing sharp finite quantum de Finetti bounds. We first extend one subsystem to $n$ copies. Without PPT, the worst-case trace-norm distance to separability is of order $1/n$ at fixed local dimensions $d_A,d_B\ge2$. Under permutation invariance, imposing PPT leaves this rate unchanged in sufficiently large dimensions. Under Bose symmetry, PPT improves the rate to $1/n^2$ whenever PPT entanglement is possible, establishing the optimality of a bound by Navascu\'es et al.~\hyperlink{cite.NOP}{[Phys. Rev. A~\textbf{80}, 052306 (2009)]}. We then extend both subsystems, to $n_a$ copies of $A$ and $n_b$ copies of $B$. Without PPT, the rate is $1/\max\{n_a,n_b\}$, so only the larger extension matters. With PPT, the optimal rate is $1/(n_an_b)^2$ under Bose symmetry and, in sufficiently large dimensions, $1/(n_an_b)$ under permutation invariance, so the one-sided rates multiply. Our classification of permutation-invariant PPT extensions in all local dimensions shows that, for $n_a=n_b=n$, the latter rate of $1/n^2$ is attained already in $3\times5$ and improves to $1/n^3$ in $3\times4$ and $1/n^4$ in $3\times3$, three low-dimensional settings where PPT constraints can be particularly effective numerically. A single PPT constraint, on half of the copies of each subsystem, suffices to attain these rates. For Bose-symmetric extensions, we derive upper bounds by adapting polynomial localization and sum-of-squares techniques of Zhao and Gan~\hyperlink{cite.ZG}{[arXiv:2610.26976v2 (2026)]} and matching lower bounds using locally filtered entanglement witnesses. For permutation-invariant extensions, we establish the upper bounds by combining local measurements, invariance under partial transposition and a decomposition of the partial trace based on Schur--Weyl duality. Matching lower bounds follow by augmenting our Bose-symmetric construction with orthogonal flags, adapting an idea of Strelchuk and Oppenheim~\hyperlink{cite.SO}{[Phys. Rev. A~\textbf{86}, 022328 (2012)]}.\par}
\medskip
\begingroup\small
\noindent\textbf{Statement.} Over the past year, we made extensive use of generative AI in developing these results. Some arose from our own reasoning, others from prompting different models. Most grew out of a combination of the two. We sketch the proof ideas of the main theorems here. The full manuscript with all analytical proofs is available on \href{https://hexagonmath.org/2612.00375}{Hexagon}~\cite{full}. We will publish the Lean code and certificates on GitHub~\cite{LeanCode}. Inspired by Blomenhofer et al.~\cite{Blom}, we are revising the exposition of the proofs to help readers understand the underlying mathematics and to give an accurate account of prior work. We invite others working on these or related problems to reach out and join us in this endeavor. We are especially grateful to Aabhas Gulati for drawing our attention to relevant work in polynomial optimization.\par
\endgroup

\section{Introduction}\label{sec:intro}
\subsection{The separability problem}
The bipartite separability problem asks whether a given quantum state is a convex combination of product states. Let $A$ and $B$ be complex Hilbert spaces of dimensions $d_A$ and $d_B$. Write $\D(A)$ for the density operators on $A$, and similarly for $B$. The set of separable states is
\[
 \Sep(A:B)=\operatorname{conv}\{\sigma_A\otimes\tau_B:
             \sigma_A\in\D(A),\ \tau_B\in\D(B)\}.
\]
When the local dimensions vary, the weak membership problem for this convex set is NP-hard even at inverse-polynomial precision~\cite{Gurvits,Gharibian}. Maximizing a linear functional over $\Sep(A:B)$ amounts to a nonconvex optimization over unit product vectors. A state has \emph{positive partial transpose} (PPT) if it remains positive semidefinite after transposition on one of the two subsystems. Every separable state is PPT~\cite{Peres}, and PPT entangled states exist precisely when $d_A,d_B\ge2$ and $d_Ad_B>6$~\cite{HHH,Hor}. In these dimensions, $\Sep(A:B)$ has no finite semidefinite representation~\cite{Fawzi}.

Doherty, Parrilo and Spedalieri (DPS) introduced a complete hierarchy of separability tests based on symmetric extensions~\cite{DPS02,DPS04}. Each level is a semidefinite program (SDP). Every separable state passes every test, and every entangled state fails at some finite level. At a finite level, failure thus certifies entanglement. Passing the test leaves a quantitative question open. \emph{If a state passes level $n$, how far can it be from the set of separable states?} Finite quantum de Finetti theorems~\cite{CKMR} give upper bounds on this distance. A common way to strengthen the test is to require the extension to be PPT across specified bipartitions. We determine how much this improves the rate of convergence and how the improvement depends on the symmetry of the extension and on which subsystems we extend.

\subsection{Symmetric extensions and PPT constraints}\label{sec:setup}
Suppose $\rho_{AB}=\sum_i p_i\,\proj{u_i}\otimes\proj{v_i}$ is separable, with unit vectors $u_i,v_i$ and probabilities $p_i$. For every $n\ge1$ it admits the extensions
\[
 X_{AB^n}=\sum_i p_i\,\proj{u_i}\otimes\proj{v_i}^{\otimes n},
 \qquad
 X_{A^nB^n}=\sum_i p_i\,\proj{u_i}^{\otimes n}\otimes\proj{v_i}^{\otimes n}.
\]
Here $B^n=B^{\otimes n}$, and similarly for $A$. The one-sided test asks whether $\rho_{AB}$ is \emph{$n$-extendible} on $B$, i.e., the $AB_1$ marginal of a state invariant under permutations of the $B$ copies. In the two-sided test we ask for a single extension with marginal $\rho_{A_1B_1}=\rho_{AB}$, invariant under permutations of the $A$ copies and, independently, of the $B$ copies. \emph{Permutation invariance} means that $U_\pi XU_\pi^\dagger=X$ for every such permutation, with $U_\pi$ its unitary representation. \emph{Bose symmetry} requires the extension to be supported on $A\otimes\Sym^n(B)$ in the one-sided case or $\Sym^n(A)\otimes\Sym^n(B)$ in the two-sided case. Both displayed extensions have this stronger symmetry. Here $\Sym^n(B)$ consists of vectors fixed by every permutation of the $n$ copies. On two qubits, for example, the singlet projector is permutation invariant, although its support is antisymmetric.

For a subset $S$ of the individual systems, write $T_S$ for transposition on those factors in fixed local bases. We call $X$ a \emph{PPT extension} if $X^{T_S}\succeq0$ for every $S$, i.e., if $X$ is PPT across every bipartition. This includes bipartitions that separate copies of the same subsystem. Both extensions above satisfy this condition. When we impose fewer PPT constraints, we specify the bipartitions. More generally, the two subsystems can have different numbers of copies. Fix local dimensions $d_A,d_B\ge2$ and integers $n_a,n_b\ge1$. For a state $X$ on $A^{n_a}\otimes B^{n_b}$, write $\rho_{AB}=X_{A_1B_1}$. Let $\Ext_{n_a,n_b}$ and $\BExt_{n_a,n_b}$ denote the sets of such marginals of permutation-invariant and Bose-symmetric extensions, respectively. A superscript $\ppt$ imposes PPT across every bipartition. Thus
\[
 \Sep\subseteq\BExt_{n_a,n_b}^{\ppt}\subseteq\Ext_{n_a,n_b}^{\ppt}\subseteq\Ext_{n_a,n_b}.
\]
The one-sided test on $B$ and the two-sided test above are the cases $(n_a,n_b)=(1,n)$ and $(n,n)$, and $(n,1)$ extends only $A$.

At fixed local dimensions, symmetry allows SDP formulations of polynomial size in the numbers of copies. For Bose symmetry one uses $\dim\Sym^n(\C^d)=\binom{n+d-1}{d-1}$~\cite{DPS04}. For permutation invariance, Schur--Weyl duality gives a block decomposition. After partial transposition one can still permute the transposed and untransposed copies of each subsystem separately.

\subsection{Finite quantum de Finetti bounds}
A finite quantum de Finetti theorem bounds the distance from the marginal $\rho_{AB}$ of a symmetric extension to the mixtures $\mix$ of product states, that is, to $\Sep=\Sep(A:B)$~\cite{CKMR}. Here $\mu$ is a probability measure on $\D(A)\times\D(B)$. For a compact convex outer approximation $K$ of $\Sep$, define
\begin{equation}\label{eq:gap}
 \Delta(K)=\max_{\rho\in K}\min_{\omega\in\Sep}\norm{\rho-\omega}_1
 =\max_{\substack{H=H^\dagger\\ \norm H_{\op}\le 1}}
       \bigl(h_K(H)-h_{\Sep}(H)\bigr),
 \qquad h_K(H)=\max_{\rho\in K}\Tr(H\rho).
\end{equation}
We use the trace norm $\norm Z_1=\Tr\sqrt{Z^\dagger Z}$, without the factor $1/2$ of the trace distance, and write $\dist_1(\rho,\Sep)=\min_{\omega\in\Sep}\norm{\rho-\omega}_1$. The second equality follows from trace-norm duality and the minimax theorem. When $K$ is one of the sets of marginals in Section~\ref{sec:setup}, $\Delta(K)$ is the worst-case de Finetti error when we retain one copy of each subsystem. It also equals the largest additive error $h_K(H)-h_{\Sep}(H)$ of the SDP relaxation of $h_{\Sep}(H)$, over all Hermitian contractions $H$.

\subsection{Overview of the results}
How much does PPT improve the approximation? How much does extending the second subsystem help? Table~\ref{tab:rates} gives the optimal convergence rates when both local dimensions are at least four.
\begin{center}
\begin{minipage}{\linewidth}
\captionof{table}{Worst-case trace-norm distance to separability with $n$ copies of each extended subsystem and fixed $d_A,d_B\ge4$. All upper and lower bounds without PPT follow from earlier work~\cite{CKMR,JV,JWX,JSZ} with only minor additional arguments. Navascu\'es, Owari and Plenio~\cite{NOP} proved the $O(n^{-2})$ upper bound for one-sided Bose-symmetric PPT extensions, and the $\Omega(n^{-1})$ lower bound for one-sided permutation-invariant PPT extensions adapts a construction of Strelchuk and Oppenheim~\cite{SO}. Table~\ref{tab:comparison} in Section~\ref{sec:prior} compares earlier bounds with our results. All upper bounds hold for arbitrary fixed local dimensions. Section~\ref{sec:dimension} gives the optimal rates in low dimensions.}\label{tab:rates}
\centering\renewcommand{\arraystretch}{1.35}
\begin{tabular*}{.97\linewidth}{@{\extracolsep{\fill}}llcc@{}}
\toprule
Extension & Symmetry & Without PPT & With PPT\\
\midrule
One-sided & Permutation invariance & $\Theta(n^{-1})$ & $\Theta(n^{-1})$\\
 & Bose symmetry & $\Theta(n^{-1})$ & $\Theta(n^{-2})$\\
\addlinespace[.25em]
Two-sided & Permutation invariance & $\Theta(n^{-1})$ & $\Theta(n^{-2})$\\
 & Bose symmetry & $\Theta(n^{-1})$ & $\Theta(n^{-4})$\\
\bottomrule
\end{tabular*}
\end{minipage}
\end{center}
Without PPT, the rate is $1/n$ in all four cases: neither Bose symmetry nor extending the second subsystem helps. With PPT, Bose symmetry improves the one-sided rate to $1/n^2$, whereas under permutation invariance it stays $1/n$. In both cases the two-sided error scales as the square of the one-sided error. To guarantee additive error at most $\varepsilon$ for every Hermitian contraction in~\eqref{eq:gap}, the two-sided test with PPT thus needs a level of order $\varepsilon^{-1/4}$ under Bose symmetry and $\varepsilon^{-1/2}$ under permutation invariance, compared with $\varepsilon^{-1}$ without PPT. Comparing computational costs also requires the sizes of the SDPs at each level.

Section~\ref{sec:main} states the main results. Theorems~\ref{thm:bose}--\ref{thm:dim} allow unequal extension sizes, and Theorem~\ref{thm:dim} determines how the optimal rate under permutation invariance depends on the local dimensions. Section~\ref{sec:prior} relates these results to previous work and restates Theorem~\ref{thm:bose} in terms of sum-of-squares certificates (Corollary~\ref{cor:sos}). Section~\ref{sec:sketch} sketches the proofs. Section~\ref{sec:extensions} treats individual PPT constraints, larger marginals, multipartite states and constrained de Finetti theorems.

\Needspace{5\baselineskip}\section{Main results}\label{sec:main}
Throughout, $X$ is an extension on $A^{n_a}\otimes B^{n_b}$ with marginal $\rho_{AB}=X_{A_1B_1}$, as in Section~\ref{sec:setup}, and the extension sizes $n_a,n_b\ge1$ are arbitrary. In the bounds below, $\mu$ is a probability measure on $\D(A)\times\D(B)$ that may depend on $X$ and need not be a product measure. Unless stated otherwise, the positive constants $c=c_{d_A,d_B}$ and $C=C_{d_A,d_B}$ may depend only on the local dimensions $d_A,d_B$. They may vary from one bound to another and are independent of $n_a,n_b$. We write $f\asymp g$ if $c\,g\le f\le C\,g$. A bound of order $r(n_a,n_b)$ is \emph{optimal} if for every $n_a,n_b$ some extension in the stated class has $\dist_1(\rho_{AB},\Sep)\ge c_{d_A,d_B}\,r(n_a,n_b)$. Together with the bound itself, this means $\Delta(K)\asymp r(n_a,n_b)$ for the set $K$ of marginals of that class, in the notation of~\eqref{eq:gap}. In Proposition~\ref{prop:baseline} and Theorems~\ref{thm:bose} and~\ref{thm:perm}, one can choose $c$ independently of $d_A,d_B$.

\begin{proposition}[Symmetric extensions without PPT constraints]\label{prop:baseline}
For every permutation-invariant extension $X$ there exists a probability measure $\mu$ such that
\begin{equation}\label{eq:no}
 \err\le\frac{C_{d_A,d_B}}{\max\{n_a,n_b\}}.
\end{equation}
This order is optimal even for Bose-symmetric extensions.
\end{proposition}
For $\min\{d_A,d_B\}=2$ and $n_a=n_b=n$, the worst-case error is \mbox{$\Delta(\Ext_{n,n})=\Delta(\BExt_{n,n})=\frac1n$.} See \full{12}{Proposition~2.2} of~\cite{full}. Section~\ref{sec:prior} relates these bounds to earlier work.

\subsection{Bose-symmetric extensions}
Navascu\'es, Owari and Plenio~\cite{NOP} proved a one-sided $O(n^{-2})$ bound under PPT and asked whether such bounds are optimal~\cite[Section~III]{NOP}. We show that the exponent is optimal whenever PPT entanglement is possible. In $2\times2$ and $2\times3$, up to exchange of the parties, every PPT marginal is separable. Theorem~\ref{thm:bose} also extends the bound to two-sided extensions, where the two one-sided rates multiply.

\begin{theorem}[Bose-symmetric PPT extensions]\label{thm:bose}
For every Bose-symmetric PPT extension $X$ there exists a probability measure $\mu$ such that
\begin{equation}\label{eq:bose}
 \err\le\frac{C_{d_A,d_B}}{n_a^2n_b^2}.
\end{equation}
This order is optimal whenever $A\otimes B$ admits PPT entanglement.
\end{theorem}
In this case the worst-case error decreases from order $n^{-2}$ for $(1,n)$ to $n^{-4}$ for $(n,n)$. The bound is uniform in $n_a/n_b$, and one may take $C_{d_A,d_B}=O((d_A+d_B)d_A^2d_B^2)$. See \full{3}{Theorem~B} and Sections~\full{13}{3} and~\full{19}{4} of~\cite{full}.

\Needspace{5\baselineskip}\subsection{Permutation-invariant extensions}
A permutation-invariant state can have support outside the symmetric subspace. This can increase the error even when every partial transpose of the extension is positive.

\begin{theorem}[Permutation-invariant PPT extensions]\label{thm:perm}
For every permutation-invariant PPT extension $X$ there exists a probability measure $\mu$ such that
\begin{equation}\label{eq:perm}
 \err\le\frac{C_{d_A,d_B}}{n_an_b}.
\end{equation}
This order is optimal whenever $d_A,d_B\ge4$.
\end{theorem}

For $n_a=1$ the one-sided error can still be of order $1/n_b$. For $n_a=n_b=n$, the upper bound improves from $O(n^{-1})$ to $O(n^{-2})$. In fact, \eqref{eq:perm} requires only the PPT constraint on $\lfloor n_a/2\rfloor$ copies of $A$. See \full{30}{Theorem~6.1} and \full{35}{Section~7.1} of~\cite{full}.

\subsection{Permutation-invariant extensions in low dimensions}\label{sec:dimension}
Under Bose symmetry, the bound of order $1/(n_a^2n_b^2)$ in Theorem~\ref{thm:bose} is optimal whenever PPT entanglement is possible. Under permutation invariance, the bound of order $1/(n_an_b)$ in Theorem~\ref{thm:perm} is optimal in sufficiently large dimensions. What happens in low dimensions? A central contribution of this work is a complete characterization of how the optimal rate depends on the local dimensions. With $n$ copies of each subsystem, the worst-case error changes from order $n^{-2}$ in $3\times5$ to $n^{-3}$ in $3\times4$ and $n^{-4}$ in $3\times3$. For two qutrits, permutation-invariant and Bose-symmetric PPT extensions thus achieve the same optimal rate. Proving the matching upper bounds in low dimensions is the most technically demanding part of this work.

For an entangled state $\tau_{AB}$, an \emph{orthogonal flag} on $A$ is a pure state supported on $\ker\tau_A$, and similarly for $B$. Which parties can reserve one dimension for a flag while retaining PPT entanglement? Write $\Pdim(s,t)$ if $\C^s\otimes\C^t$ admits PPT entanglement, equivalently $\min\{s,t\}\ge2$ and $st>6$. When $\Pdim(d_A,d_B)$ holds, define
\[
 \mathcal F_{d_A,d_B}=\{(i,j)\in\{0,1\}^2:\Pdim(d_A-i,d_B-j)\},
 \qquad f=\max_{(i,j)\in\mathcal F_{d_A,d_B}}(i+j).
\]
Here $i=1$ means Alice reserves a flag and $j=1$ means Bob does. Thus $f$ is the maximum number of parties that can reserve a flag simultaneously while retaining PPT entanglement.

\begin{theorem}[Dimension dependence of permutation-invariant PPT extensions]\label{thm:dim}
Suppose that $A\otimes B$ admits PPT entanglement. For every permutation-invariant PPT extension $X$ to $n_a$ copies of $A$ and $n_b$ copies of $B$, there exists a probability measure $\mu$ such that
\begin{equation}\label{eq:flags}
 \err\le \frac{C_{d_A,d_B}}{n_a^2n_b^2}\max_{(i,j)\in\mathcal F_{d_A,d_B}} n_a^i n_b^j.
\end{equation}
In particular, for $n_a=n_b=n$,
\[
 \err\le \frac{C_{d_A,d_B}}{n^{4-f}}.
\]
Both bounds are optimal. They hold already under the single balanced PPT constraint of Corollary~\ref{cor:balanced}.
\end{theorem}
Equivalently, the worst-case trace-norm distance to separability for $n$ copies of each subsystem satisfies
\[
 \Delta(\Ext^{\ppt}_{n,n})=\Theta\bigl(n^{-(4-f)}\bigr).
\]
The factor $1/(n_a^2n_b^2)$ in~\eqref{eq:flags} is the Bose-symmetric rate of Theorem~\ref{thm:bose}. A flag on Alice's side multiplies this rate by $n_a$, and a flag on Bob's side multiplies it by $n_b$. Maximizing over the admissible choices of flags gives the optimal convergence rate for permutation-invariant PPT extensions. Table~\ref{tab:dim} lists the rates for all local dimensions admitting PPT entanglement.
\begin{center}
\begin{minipage}{\linewidth}
\captionof{table}{Worst-case trace-norm distance to separability for permutation-invariant PPT extensions at fixed local dimensions. Exchanging the parties exchanges the two one-sided columns. The $O(n^{-1})$ upper bounds for one-sided extensions hold already without PPT~\cite{CKMR}; the matching lower bounds adapt the flag construction of~\cite{SO}.}\label{tab:dim}
\centering\renewcommand{\arraystretch}{1.28}
\begin{tabular*}{.98\linewidth}{@{\extracolsep{\fill}}lccc@{}}
\toprule
Local dimensions & Extend $A$ only & Extend $B$ only & Extend both\\
$(d_A,d_B)$ & $(n,1)$ & $(1,n)$ & $(n,n)$\\
\midrule
$2\times4$ & $\Theta(n^{-2})$ & $\Theta(n^{-2})$ & $\Theta(n^{-4})$\\
$3\times3$ & $\Theta(n^{-2})$ & $\Theta(n^{-2})$ & $\Theta(n^{-4})$\\
$2\times d_B$, $d_B\ge5$ & $\Theta(n^{-2})$ & $\Theta(n^{-1})$ & $\Theta(n^{-3})$\\
$3\times4$ & $\Theta(n^{-1})$ & $\Theta(n^{-1})$ & $\Theta(n^{-3})$\\
$3\times d_B$, $d_B\ge5$ & $\Theta(n^{-1})$ & $\Theta(n^{-1})$ & $\Theta(n^{-2})$\\
$d_A,d_B\ge4$ & $\Theta(n^{-1})$ & $\Theta(n^{-1})$ & $\Theta(n^{-2})$\\
\bottomrule
\end{tabular*}
\end{minipage}
\end{center}

\Needspace{3\baselineskip}In $3\times4$, Alice can reserve a flag and leave a $2\times4$ system, or Bob can reserve one and leave a $3\times3$ system. Reserving both flags leaves $2\times3$, where every PPT state is separable. Thus each one-sided error is of order $1/n$, yet the two-sided error decays as $1/n^3$, strictly faster than the product of the one-sided errors. For $n_a\le n_b$, the optimal rate is $1/(n_a^2n_b)$. Section~\ref{sec:dimsketch} explains why the flag construction gives the optimal rate. See also \full{4}{Theorem~C} of~\cite{full}.

\lead{A reference system of arbitrary dimension}
For a permutation-invariant extension to $n$ copies of $B$, suppose $\Pdim(d_A,d_B-1)$ fails. Under the balanced PPT constraint the error is at most $C_{d_B}/n^2$, where the constant is independent of the dimension of the reference system $A$. In particular, this holds for a qubit $B$ and arbitrary $A$. See \full{37}{Theorem~7.2} of~\cite{full}. Without PPT constraints, Li et al.~\cite{Li} showed that a state with a qubit $B$ has a permutation-invariant extension to $n$ copies of $B$ if and only if it has a Bose-symmetric one.

\subsection{Unequal extension sizes}
Suppose $n_a\le n_b$. Without PPT, the rate in~\eqref{eq:no} depends only on $n_b$. With PPT, the dependence on the smaller extension size is linear in $1/n_a$ under permutation invariance and quadratic in $1/n_a$ under Bose symmetry, for $d_A,d_B\ge4$. For example, take $n_a=\lfloor n^\alpha\rfloor$ and $n_b=n$ with $0\le\alpha\le1$. Then
\begin{equation}\label{eq:interpolate}
\begin{aligned}
 \Delta(\Ext_{n_a,n_b})&=\Theta(n^{-1}), & \Delta(\BExt_{n_a,n_b})&=\Theta(n^{-1}),\\
 \Delta(\Ext^{\ppt}_{n_a,n_b})&=\Theta(n^{-(1+\alpha)}), & \Delta(\BExt^{\ppt}_{n_a,n_b})&=\Theta(n^{-(2+2\alpha)}).
\end{aligned}
\end{equation}
In particular, $\lfloor\sqrt n\rfloor$ copies of $A$ and $n$ copies of $B$ give errors of order $n^{-3/2}$ and $n^{-3}$ in the two PPT tests. These intermediate rates do not follow from the bounds for one-sided extensions and for $n_a=n_b$.

\subsection{A single balanced PPT constraint}
For a permutation-invariant extension, positivity of $X^{T_S}$ depends only on how many copies of each subsystem lie in $S$, and $S$ can be replaced by its complement. This leaves about $(n_a+1)(n_b+1)/2$ distinct PPT constraints. A single one suffices for all three theorems.

\begin{corollary}[Balanced PPT constraint]\label{cor:balanced}
The upper bounds in Theorems~\ref{thm:bose}--\ref{thm:dim} hold, up to dimension-dependent constants, under the single constraint
\begin{equation}\label{eq:balanced}
 X^{T_S}\succeq0,\qquad
 S=\{A_1,\ldots,A_{\lfloor n_a/2\rfloor}\}
 \cup\{B_1,\ldots,B_{\lfloor n_b/2\rfloor}\}.
\end{equation}
The matching lower bounds hold even with PPT across all bipartitions.
\end{corollary}
For $n_a=1$ the set $S$ contains $\lfloor n_b/2\rfloor$ copies of $B$. For one-sided Bose-symmetric extensions, the bound of~\cite{NOP} already uses only this constraint. Equality of the rates does not imply equality of the sets of marginals at a fixed level. See \full{11}{Proposition~2.1} of~\cite{full} for the reduction to a smaller extension used in the proof.

\section{Relation to previous work}\label{sec:prior}
This section separates what was known, what follows from earlier work with additional arguments, and what is new. Table~\ref{tab:comparison} summarizes the comparison for $d_A,d_B\ge4$. A finite de Finetti theorem often gives an explicit separable approximation. Its trace-norm error is an upper bound on the distance to separability. To prove optimality one must exhibit, at each level, an extension whose marginal is at least the claimed distance from \emph{every} separable state.

\subsection{Symmetric extensions without PPT constraints}
Christandl, K\"onig, Mitchison and Renner~\cite[Theorem~II.7$'$]{CKMR} proved a finite quantum de Finetti theorem with a reference system. For $\Ext_{1,n}$ it bounds the trace-norm error by $4d_B^2/n$. For $\BExt_{1,n}$, Navascu\'es, Owari and Plenio~\cite[Corollary~5, Eq.~(16)]{NOP} give the bound $2(d_B-1)/(n+d_B-1)$. For $n_a\le n_b$, apply the one-sided bound on $B$ with $A_1$ as reference. Exchanging the parties for $n_a>n_b$ gives the upper bound in Proposition~\ref{prop:baseline}. Jeronimo, Wu and Xu~\cite[Theorem~1.4 and Corollary~1.5]{JWX} directly treat two-sided extensions. With $d=\min\{d_A,d_B\}$, their upper bounds in our normalization are
\[
 \Delta(\BExt_{n_a,n_b})\le\sqrt{\frac{d-1}{n_an_b}},
 \qquad
 \Delta(\Ext_{n_a,n_b})\le\sqrt{\frac{d^2-1}{n_an_b}}.
\]
For $n_a=n_b$ and $d_A=d_B$, Jeronimo, Wu and Xu~\cite[p.~6]{JWX} also note that the Bose-symmetric bound is optimal up to constants. For $n_a\ll n_b$ at fixed dimensions the one-sided bound on $B$ is stronger. When $d=2$, combining the Bose-symmetric bound with the qubit extension theorem of Li et al.~\cite[Theorem~2]{Li} and the random purification channel~\cite{TWZ,GML} applied to the other subsystem gives $1/\sqrt{n_an_b}$ under permutation invariance~\cite[Proposition~2.2]{full}. For $n_a=n_b=n$ this is the upper bound in the exact value $1/n$ stated after Proposition~\ref{prop:baseline}.

Johnson and Viola~\cite[Theorem~III.8]{JV} determined the one-sided extendibility threshold for isotropic states. Jakab, Solymos and Zimbor\'as~\cite[Eqs.~(17)--(18)]{JSZ} obtained the two-sided threshold. Evaluating the overlap with a maximally entangled state in their Bose-symmetric construction gives the lower bound in Proposition~\ref{prop:baseline}. Navascu\'es, Owari and Plenio~\cite[Eqs.~(30)--(31)]{NOP} already showed, with a Dicke state, that the $1/n$ scaling of their bound on the robustness of entanglement cannot be improved. The same state gives the correct order in trace norm after regrouping the qubits and testing the two-qubit marginal.

\subsection{Symmetric extensions with PPT constraints}
DPS~\cite{DPS02,DPS04} already considered PPT constraints and support on the symmetric subspace. For one-sided Bose-symmetric extensions with PPT constraints, Navascu\'es, Owari and Plenio proved the following trace-norm estimate for $n\ge2$
\[
 \dist_1(\rho_{AB},\Sep)\le g_n,
 \qquad g_n\sim \frac{2j_{d_B-2,1}^2}{n^2},
\]
where $j_{\nu,1}$ is the first positive zero of the Bessel function $J_\nu$~\cite[Corollary~5, Eqs.~(11) and~(19)]{NOP}. Their result uses only the balanced PPT constraint. In their qubit state-estimation example, the upper bounds from the PPT hierarchy are exact from the second level~\cite[Sec.~V.A, Fig.~1]{NOP}.

For block-positive observables, Fang and Fawzi~\cite[Theorem~15]{FF} bound the support function of the one-sided Bose-symmetric PPT hierarchy multiplicatively. Shifting a Hermitian contraction $H$ to $I+H$ and using~\eqref{eq:gap} gives an additive error bound of $O(d_B^2/n^2)$ for $n\ge C'd_B$. Their lower bound~\cite[Theorem~10]{FF} concerns a parameter of the approximation kernel. It leaves open the trace-norm distance to separability. Fawzi's nonrepresentability theorem~\cite{Fawzi} rules out exactness at a finite level whenever PPT entanglement exists. Harrow, Natarajan and Wu~\cite{HNW} gave the first quantitative limits on the convergence of the hierarchy with PPT constraints: constant accuracy requires a number of levels that grows at least like $\log d$, up to lower-order factors, in the local dimension $d$. Gharibian, Hecht and Rudolph~\cite{GHR} strengthened the corresponding lower bounds on the size of general semidefinite programs. At fixed local dimensions, a quantitative lower bound is needed to determine how fast the error tends to zero.

Under permutation invariance, the orthogonal flag construction of Strelchuk and Oppenheim~\cite{SO} gives lower bounds. They place one subsystem of a PPT entangled pair uniformly among the copies~\cite[Eqs.~(2) and~(4)]{SO}. For a related family they give a trace-norm lower bound of order $1/n$ for PPT states with an $n$-fold permutation-invariant extension~\cite[Lemmas~2 and~3]{SO}. Sections~\ref{sec:flags} and~\ref{sec:dimsketch} explain how to use flags on one or both sides so that the extension itself is PPT across all bipartitions.

\subsection{Polynomial optimization and unequal extension sizes}\label{sec:sos}
DPS~\cite{DPS04} related PPT extensions to sums of squares. Fang and Fawzi~\cite[Theorem~12]{FF} established this duality for one-sided extensions. Gribling, Laurent and Steenkamp~\cite[Section~5.4]{GLS} proved the one-sided moment characterization and noted that it extends to two-sided extensions with unequal numbers of copies. Doherty and Wehner~\cite{DW} obtained a convergence rate $1/\ell$ for sums of squares of degree $\ell$ on the sphere from a real de Finetti theorem, which Fang and Fawzi~\cite{FF} improved to $1/\ell^2$. On a product of two spheres, Magron~\cite[Theorem~3]{Magron} proved a rate $1/t^2$ in a single total order $t$. We determine the optimal uniform additive error with separate degree bounds.

Zhao and Gan~\cite[Theorems~10.9 and~10.10]{ZG} proved that trigonometric sum-of-squares certificates on the full torus require degree of order $\delta^{-1/4}$ at positivity margin $\delta$, and that this order is sharp. Our proof of Theorem~\ref{thm:bose} adapts both parts of their argument to separate degree bounds on a product of spheres (Section~\ref{sec:bsketch}). We also improve the constant in their Lemma~10.6 from $6000N^6$ to $48N+1$ for $N$ real variables. All constants in our upper bound are explicit and polynomial in the local dimensions, with $C_{d_A,d_B}=O((d_A+d_B)d_A^2d_B^2)$ in Theorem~\ref{thm:bose}; the constant in their Theorem~10.9 is not made explicit.

For a Hermitian observable $H$, the support function $h_{\Sep}(H)$ is the maximum of $p_H(u,v)=\langle u\otimes v,H(u\otimes v)\rangle$ over unit vectors $u,v$. On this product of unit spheres, let $\Sigma_{n_a,n_b}$ consist of sums of squares of real polynomials in the real and imaginary coordinates of $u,v$. Before squaring, each polynomial is homogeneous of degree $n_a$ in the coordinates of $u$ and degree $n_b$ in those of $v$.

\begin{corollary}[Optimal additive error for sums of squares]\label{cor:sos}
For every Hermitian $H$,
\[
 h_{\BExt^{\ppt}_{n_a,n_b}}(H)=\min\{t:t-p_H\in\Sigma_{n_a,n_b}\}.
\]
The least $\varepsilon\ge0$ for which $h_{\Sep}(H)+\varepsilon-p_H\in\Sigma_{n_a,n_b}$ for every Hermitian contraction $H$ equals $\Delta(\BExt^{\ppt}_{n_a,n_b})$. It has order $(n_an_b)^{-2}$ whenever PPT entanglement is possible and is zero otherwise.
\end{corollary}

The identity uses PPT across all bipartitions. See \full{23}{Corollary~4.3} of~\cite{full}. Blomenhofer et al.~\cite[Theorems~2.10 and~2.17]{Blom} give bounds on the hypercube in terms of \emph{total} degree. Their Theorem~2.19 extends the rate $k^{-4}$, with constants depending on the polynomial, to Archimedean sets satisfying a constraint qualification, including the unit sphere. Such constants do not bound the trace-norm distance, which requires uniformity over all Hermitian contractions. Restricting the hypercube certificate to the spheres, embedding the Choi--Lam quartic~\cite{CL} in an entanglement witness and using the one-sided estimate~\cite{NOP} give, for $n_a\le n_b$ and $d_A,d_B\ge4$,
\begin{equation}\label{eq:cube}
 \frac{c_{d_A,d_B}}{n_b^4}\ \le\ \Delta(\BExt^{\ppt}_{n_a,n_b})\ \le\
 C_{d_A,d_B}\min\left\{\frac1{n_a^4},\frac1{n_b^2}\right\}.
\end{equation}
For comparable $n_a,n_b$ the bounds in~\eqref{eq:cube} agree up to constants. For $n_a=\lfloor\sqrt{n_b}\rfloor$ they leave a gap between $n_b^{-4}$ and $n_b^{-2}$, while Theorem~\ref{thm:bose} gives order $n_b^{-3}$. An additional Chebyshev rescaling gives the sharp lower bound $c_{d_A,d_B}/(n_an_b)^2$ in these dimensions (\full{65}{Appendices~C.1--C.3} of~\cite{full}). Theorem~\ref{thm:bose} gives both bounds, including in $3\times3$ and $2\times4$. Thus, for $d_A,d_B\ge4$, the lower bound and the rate for comparable extension sizes follow from earlier work with additional arguments. The new content of Theorem~\ref{thm:bose} is the upper bound for unequal extension sizes and both bounds in the remaining dimensions, including $3\times3$ and $2\times4$.

\begin{center}
\begin{minipage}{\linewidth}
\captionof{table}{Bounds stated in earlier work and the additional arguments in~\cite{full} for $d_A,d_B\ge4$, $n_a\le n_b$. All rows except the first impose PPT across every bipartition.}\label{tab:comparison}
\small\renewcommand{\arraystretch}{1.30}\setlength{\tabcolsep}{6.5pt}
\begin{tabularx}{\linewidth}{@{}>{\raggedright\arraybackslash}p{.167\linewidth}YY>{\raggedright\arraybackslash}p{.157\linewidth}@{}}
\toprule
Setting & Previously known bounds & Additional arguments & Optimal rate\\
\midrule
No PPT, either symmetry
& $O(n^{-1})$ for $(1,n)$~\cite{CKMR,NOP}. For Bose symmetry, $\Theta(n^{-1})$ at $(n,n)$ if $d_A=d_B$~\cite{JWX}.
& Apply the one-sided bound on $B$ and use the isotropic states of~\cite{JSZ}.
& $\Theta(n_b^{-1})$ \newline Prop.~\ref{prop:baseline}\\
\addlinespace[.8em]
Bose symmetry \newline $(1,n)$
& $O(n^{-2})$ in trace norm~\cite{NOP}
& Chebyshev rescaling in \full{66}{App.~C.3} of~\cite{full} gives $\Omega(n^{-2})$.
& $\Theta(n^{-2})$ \newline Thm.~\ref{thm:bose}\\
\addlinespace[.8em]
Bose symmetry \newline $(n,n)$
& $O(n^{-4})$ and $\Omega(n^{-4})$ on the hypercube~\cite{Blom} and on the torus~\cite{ZG}
& Restrict to spheres and embed the quartic in an entanglement witness.
& $\Theta(n^{-4})$ \newline Thm.~\ref{thm:bose}\\
\addlinespace[.8em]
Bose symmetry \newline $(n_a,n_b)$
& One-sided and total-degree bounds~\cite{NOP,Blom}
& Rescaling gives the lower bound. Localization gives the upper bound.
& $\Theta((n_an_b)^{-2})$ \newline Thm.~\ref{thm:bose}\\
\addlinespace[.8em]
Permutation invariance \newline $(1,n)$
& $O(n^{-1})$ without PPT~\cite{CKMR}. $\Omega(n^{-1})$ for PPT states with $n$-fold extensions~\cite{SO}.
& Adapting the flag construction of~\cite{SO} keeps the extension PPT across all bipartitions.
& $\Theta(n^{-1})$ \newline Thm.~\ref{thm:perm}\\
\addlinespace[.8em]
Permutation invariance \newline $(n_a,n_b)$
& $O(n_b^{-1})$~\cite{CKMR} and $O((n_an_b)^{-1/2})$~\cite{JWX} without PPT
& The upper bound is new (Section~\ref{sec:flags}). Flags on both sides give $\Omega((n_an_b)^{-1})$.
& $\Theta((n_an_b)^{-1})$ \newline Thm.~\ref{thm:perm}\\
\bottomrule
\end{tabularx}
\end{minipage}
\end{center}
Table~\ref{tab:comparison} is restricted to $d_A,d_B\ge4$. For the low-dimensional rates of Theorem~\ref{thm:dim} we know of no earlier bounds beyond those above.

\section{Proof sketches}\label{sec:sketch}
By~\eqref{eq:gap}, to bound the de Finetti error by $\varepsilon$ it suffices to show that $\Tr(W\rho_{AB})\ge-\varepsilon$ for every $W=h_{\Sep}(H)I-H$ with $H$ a Hermitian contraction. Each such $W$ is \emph{block positive}, meaning that
\[
 p_W(u,v)=\langle u\otimes v,W(u\otimes v)\rangle\ge0
 \qquad(u\in A,\ v\in B).
\]
All three upper bounds expand $p_W$ around a product vector. The expansion has degree at most four. Nonnegativity on product vectors relates the cubic terms, which can have either sign, to the quadratic and quartic terms. The PPT constraints allow us to exploit these relations when evaluating the expansion on an extended quantum state.

The symmetry determines how accurately we can localize around a product vector. Under Bose symmetry, PPT allows us to localize each vector to an angle of order $1/n$, leading to an error of order $1/(n_a^2n_b^2)$ (Section~\ref{sec:bsketch}). Under permutation invariance, we select reference vectors such that a retained copy lies outside its reference direction with probability $O(1/n)$ on average. This gives an upper bound of order $1/(n_an_b)$ (Section~\ref{sec:flags}). In low dimensions the two parties cannot always realize their worst one-sided rates simultaneously. Determining which combinations are possible leads to Theorem~\ref{thm:dim} (Section~\ref{sec:dimsketch}). Throughout the sketches we assume PPT across every bipartition. \full{11}{Proposition~2.1} of~\cite{full} reduces the balanced constraint to this case up to constant factors in the extension sizes.

\subsection{Bose-symmetric PPT extensions}\label{sec:bsketch}
\lead{Moments and positivity on squares}
If $X$ is a mixture of projectors onto $u^{\otimes n_a}\otimes v^{\otimes n_b}$, the entries of its marginals are moments of the coordinates of $u,v$ and their complex conjugates. For a general Bose-symmetric $X$, we can still use these entries to define a linear functional $L_X$ on polynomials in the same commuting variables, adapting the moment construction of Gribling, Laurent and Steenkamp~\cite[Section~5.4]{GLS}. For example,
\[
 L_X(u_i\bar u_j v_k\bar v_l)=\bra{ik}\rho_{AB}\ket{jl},
 \qquad L_X(p_W)=\Tr(W\rho_{AB}).
\]
We set a moment to zero if, for either party, the degrees in the coordinates and their conjugates differ. Partial traces impose the unit sphere constraints $\norm u^2=\norm v^2=1$ on the moments. A probability measure representing all these moments need not exist. What the PPT extension does provide is positivity on squares,
\[
 L_X(|q|^2)\ge0\qquad(\deg_u q\le n_a,\ \deg_v q\le n_b),
\]
where each degree counts coordinates and their conjugates together.

For a holomorphic polynomial $q$ homogeneous in each party's coordinates, $L_X(|q|^2)$ is a quadratic form in a marginal of $X$. Conjugating some of the tensor factors amounts to transposing the corresponding copies of that marginal. For general $q$, group the monomials by the difference between their degrees in the coordinates and their conjugates for each party. Cross terms between groups vanish. Within a group, multiplication by powers of $\norm u^2$ and $\norm v^2$ equalizes the degrees without changing the moments. Each group thus gives a quadratic form in a positive partial transpose. The difficulty is that $p_W$, although nonnegative on all product vectors, need not be a sum of such squares. We overcome this difficulty by localizing around product vectors.

\lead{Localization}
We adapt the localization argument of Zhao and Gan~\cite[Section~10.4]{ZG} to a product of two unit spheres. For $n\ge2$ choose a kernel $K_n(u,x)=g_n(\operatorname{Re}\langle x,u\rangle)^2$, where $g_n$ is a real polynomial of degree at most $n-2$. For each unit vector $u$, integration over the centers $x$ with respect to the uniform probability measure gives
\[
 \int K_n(u,x)\,\de x=1,\qquad
 \int K_n(u,x)\norm{u-x}^4\,\de x=O_d(n^{-4}).
\]
The coherent-state kernels $|\langle x,u\rangle|^{2n}$ of standard de Finetti theorems~\cite{CKMR} are squared moduli of holomorphic polynomials and have angular width of order $1/\sqrt n$ in projective space. Positivity on squares involving both coordinates and their conjugates allows us to use the narrower kernels above. Suppose $2\le n_a\le n_b$. For fixed centers $x,y$ define the localized functional
\[
 L_{x,y}(f)=L_X\bigl(K_{n_a}(u,x)K_{n_b}(v,y)f(u,v)\bigr).
\]
The choice of degrees leaves room to multiply the kernel factors $g_{n_a}g_{n_b}$ by a quadratic polynomial $q$ before squaring. Thus $L_{x,y}(|q|^2)\ge0$.

For $0<\lambda\le1$ write $t=(t_A,t_B)=(\lambda(u-x),v-y)$ and expand about $(\lambda x,y)$,
\[
 \lambda^2 p_W(u,v)=p_W(\lambda u,v)=J(t)+p_W(t_A,t_B),
\]
where $J$ contains the terms through degree three. Block positivity and $\norm W_{\op}\le2$ give $J(t)\ge-p_W(t_A,t_B)\ge-\tfrac12\norm t^4$. A sharper form of~\cite[Lemma~10.6]{ZG} shows that $J(t)+C\norm t^4$ is a sum of squares of quadratic polynomials. We must also control the quartic remainder under $L_{x,y}$. Its pointwise nonnegativity alone is insufficient. Since $W+2I\succeq0$,
\[
 p_W(t_A,t_B)+\tfrac12\norm t^4
 =p_{W+2I}(t_A,t_B)+\tfrac12\bigl(\norm{t_A}^2-\norm{t_B}^2\bigr)^2
\]
is again a sum of squares. Together these two certificates give $L_{x,y}(\lambda^2p_W)\ge-C' L_{x,y}(\norm t^4)$.

\lead{Why the one-sided rates multiply}
By normalization of the kernels and the sphere constraints, averaging $L_{x,y}$ over the centers recovers $L_X$ on the polynomials under consideration. The fourth moments give the key estimate
\begin{equation}\label{eq:scale}
 \lambda^2\Tr(W\rho_{AB})\ \ge\
 -C_{d_A,d_B}\left(\frac{\lambda^4}{n_a^4}+\frac1{n_b^4}\right).
\end{equation}
At $\lambda=1$ this gives only $O(n_a^{-4})$ for $n_a\le n_b$. Choosing $\lambda=n_a/n_b$ makes both terms on the right of order $n_b^{-4}$. Dividing by $\lambda^2$ introduces a factor of $(n_b/n_a)^2$, giving the bound $O(1/(n_a^2n_b^2))$. The case $n_a=1$, $n_b\ge2$ is the one-sided bound~\cite[Eq.~(19)]{NOP}, and for $n_a=n_b=1$ the bound is trivial. See \full{13}{Section~3} of~\cite{full}.

\lead{Matching lower bounds}
The lower bound exploits the converse relationship between PPT extensions and sums of squares. Suppose $V$ is block positive and $p_V+\delta\notin\Sigma_{n_a,n_b}$ for some $\delta>0$, with $\Sigma_{n_a,n_b}$ as in Section~\ref{sec:sos}. Applying Corollary~\ref{cor:sos} to $-V$ gives a Bose-symmetric PPT extension whose marginal satisfies $\Tr(V\rho_{AB})<-\delta$. Since $\Tr(V\sigma)\ge0$ for every separable state $\sigma$, trace-norm duality gives
\[
 \dist_1(\rho_{AB},\Sep)\ge\frac{\delta}{\norm V_{\op}} .
\]
We therefore seek operators $V$ of norm $O(n_a^2n_b^2)$ for which a fixed $\delta>0$ works.

The starting points are the Choi witness in $3\times3$ and the Ha--Kye witness in $4\times2$~\cite{Choi,HaKye,Fawzi}. Up to exchanging the parties, every bipartite space admitting PPT entanglement contains one of these two spaces. For either witness $W$, choose suitable unit vectors $e_A,e_B$ and consider
\[
 f(x,y)=p_W(e_A+x,e_B+y),
 \qquad x\perp e_A,\quad y\perp e_B .
\]
By Fawzi's analysis~\cite{Fawzi}, $f$ cannot be written as a sum of squares of real polynomials that are affine in each variable separately.

How can this obstruction exclude certificates of arbitrarily high degrees? We magnify a neighborhood on which the polynomial factors of a hypothetical certificate admit accurate affine approximations. With $P_A=\proj{e_A}$ and $P_B=\proj{e_B}$, define
\[
 D_A=P_A+\frac{n_a}{\eta}(I-P_A),\qquad
 D_B=P_B+\frac{n_b}{\eta}(I-P_B)
\]
for a small fixed $\eta>0$, and set $V=(D_A\otimes D_B)W(D_A\otimes D_B)$. The filters magnify neighborhoods of radii $\eta/n_a$ and $\eta/n_b$ to constant size. For instance, $D_A(e_A+(\eta/n_a)x)=e_A+x$.

Suppose $p_V+\delta=\sum_h q_h^2$ is a certificate on the product of spheres, with $0<\delta\le1$. The certificate itself bounds the vector $q=(q_h)_h$ of polynomial factors,
\[
 \norm{q(u,v)}\le(\norm W_{\op}+1)^{1/2}\norm{D_Au}\norm{D_Bv}.
\]
Restrict each variable to circles through its reference vector. A Bernstein estimate using this bound controls the error of the first-order approximation in each variable. On rescaling the two neighborhoods and accounting for normalization, the resulting approximation to $q$ is affine in each variable separately. Its error on a fixed finite set of interpolation points is $O(\eta)$, uniformly in the extension sizes and the number of squares. Squaring and summing would therefore approximate $f$ on this set with error $O(\eta+\delta)$. We choose the points to determine every polynomial of degree at most two in each variable. Agreement on these points would then imply a polynomial identity, which Fawzi's obstruction excludes. Since the cone of sums of squares of separately affine polynomials on this set is closed, its distance from $f$ is strictly positive. Choosing $\eta$ and $\delta$ sufficiently small gives a contradiction. Finally, $\norm V_{\op}\le\norm{D_A}_{\op}^2\norm{D_B}_{\op}^2\norm W_{\op}=O(n_a^2n_b^2)$, giving the desired lower bound.

This adapts the localization argument of Zhao and Gan~\cite[Theorem~10.10]{ZG} to separate degree bounds. The choice of filters draws on the rescaling arguments in~\cite{Reznick,DPS04}. See \full{19}{Proposition~4.1} and \full{21}{Section~4.2} of~\cite{full}. Explicit alternative constructions appear in \full{70}{Sections~S1--S2}.

\Needspace{12\baselineskip}\subsection{Permutation-invariant PPT extensions}\label{sec:flags}
\lead{The lower bound from orthogonal flags}
Fix a PPT entangled state $\tau$ on $\C^3\otimes\C^3$. For $d_A,d_B\ge4$, each party can reserve a unit vector orthogonal to its qutrit subspace as a flag. Adapting Strelchuk and Oppenheim~\cite[Eqs.~(2) and~(16)]{SO}, choose $i,j$ uniformly and independently, put $\tau$ on $A_iB_j$ and prepare the other copies in their flag states. The mixture is permutation invariant and PPT across every bipartition. It generally has support outside the symmetric subspaces. The probability that $\tau$ occupies $A_1B_1$ is $1/(n_an_b)$. Since each party can distinguish the flag from the qutrit subspace, the identity in \full{35}{Section~7.1} of~\cite{full} gives
\[
 \dist_1(\rho_{AB},\Sep)=\frac{1}{n_an_b}\,\dist_1(\tau,\Sep).
\]

\lead{The idea of the upper bound}
For a general extension we use local measurements to select reference vectors $e_A,e_B$ that play the role of flags. We call a copy \emph{excited} if it is found in the orthogonal complement of its reference vector. As above, the probability that both retained copies are excited will be small. The difficulty lies in the coherences between the reference vectors and the excitations. For example, the two-qutrit extension in \full{25}{Section~5.1.2} of~\cite{full} is PPT across the Alice--Bob bipartition and has at most one excitation per party. With $n$ copies each, the joint excitation probability is $O(n^{-2})$, yet the marginal has distance of order $1/n$ from separability. We use the additional PPT constraints within Alice's copies to control the coherences.

\lead{From PPT to transposition invariance}
Following Huber et al.~\cite{Huber}, apply to each copy of $A$ the map
\[
 \mathcal R(Z)=\tfrac12\bigl(J_+ZJ_+^\dagger+J_-Z^{\T}J_-^\dagger\bigr),
 \qquad J_\pm u=(1,\pm i)^{\T}\otimes u/\sqrt2 .
\]
Transposition exchanges the two terms and hence fixes their sum. Although $\mathcal R$ is not completely positive, applying it to all $n_a$ copies gives a mixture of isometric images of partial transposes of $X$, all positive by PPT. This makes the state invariant under transposition on each of Alice's copies at the cost of doubling her local dimension. Projecting one retained copy onto the range of $J_+$ recovers the original marginal with probability $1/2$.

Purification is a familiar route from permutation invariance to Bose symmetry~\cite{CKMR}. Each party applies the random purification channel~\cite{TWZ,GML} to obtain Bose symmetry on enlarged copies. The purified state can lose PPT across bipartitions separating copies of the same party, so Theorem~\ref{thm:bose} does not apply directly. Each party performs a covariant measurement on about half of its enlarged copies. Bob uses the outcome vector as his reference. On Alice's side the conditional one-copy marginal after discarding the purifying system is real. We choose a real purification of this marginal as her reference vector. Uhlmann's theorem allows us to align the outcome vector with it by a unitary on the purifying system, controlling the loss in overlap. Averaging Alice's instrument with its complex conjugate then ensures invariance under transposition of all her remaining copies together.

\lead{Bounding the number of excitations}
Let $m_A=\lceil n_a/2\rceil$ and $m_B=\lceil n_b/2\rceil$ be the numbers of remaining copies and let $N_A=\sum_{i=1}^{m_A}(I-\proj{e_A})_i$ count Alice's excitations. Define $N_B$ analogously. When $r$ copies of a Bose-symmetric state of local dimension $d$ are measured and $m$ copies retained, the covariant measurement outcome $u$ satisfies
\[
 \E\av{N_u}=m\frac{d-1}{r+d},\qquad
 \E\av{N_u(N_u-1)}=m(m-1)\frac{(d-1)d}{(r+d)(r+d+1)}.
\]
Measuring half the copies therefore keeps the second moment bounded. The modification of Alice's reference vector preserves this bound up to a constant. Writing $\omega$ for the joint outcome and brackets for expectation in the conditional state, we obtain $\E_\omega\av{N_A^2+N_B^2}_\omega\le C_{d_A,d_B}$. By symmetry, the individual and joint excitation probabilities of the retained copies are
\[
 \alpha_A=\frac{\av{N_A}_\omega}{m_A},\qquad
 \alpha_B=\frac{\av{N_B}_\omega}{m_B},\qquad
 \gamma=\frac{\av{N_AN_B}_\omega}{m_A m_B}.
\]

\Needspace{7\baselineskip}\lead{A local estimate for the distance to separability}
If the conditional marginal $\rho_\omega$ on $A_1B_1$ were block diagonal in the four local excitation sectors, only the doubly excited block could be entangled. In every other block one party occupies a fixed pure state. Even with coherences we obtain the same order of error. For the conditional states above and $M=m_A m_B$,
\begin{equation}\label{eq:local}
 M\,\dist_1(\rho_\omega,\Sep)\le C_{d_A,d_B}D,\qquad
 D=1+m_A^2\alpha_A^2+m_B^2\alpha_B^2+M\gamma .
\end{equation}
To see why this suffices, observe that $m_i^2\alpha_i^2\le\av{N_i^2}_\omega$ for $i=A,B$ and $M\gamma\le\tfrac12\av{N_A^2+N_B^2}_\omega$, so $\E D=O(1)$. Averaging~\eqref{eq:local}, tracing out the purifying systems and undoing the local embedding gives the desired $O(1/(n_an_b))$ bound. We sketch the proof of~\eqref{eq:local} because the same estimate, with different scale parameters $m_A,m_B$, also yields the improved rates in low dimensions.

\lead{Controlling the coherences}
Choose unit vectors $u,v$ maximizing $\kappa=\langle u\otimes v,\rho_\omega(u\otimes v)\rangle$. Alice can choose $u$ real by transposition invariance. Averaging over a product basis bounds $\kappa$ below by the reciprocal of the enlarged joint dimension. By maximality, Alice's marginal dominates $\kappa\proj u$, so $1-|\langle e_A,u\rangle|^2\le\alpha_A/\kappa$, and similarly for Bob. Changing reference vectors thus increases $D$ by at most a dimension-dependent factor. Stationarity makes the matrix elements of $\rho_\omega$ between $u\otimes v$ and single excitations vanish, eliminating their contribution to the witness expectation.

For $W$ as above on the enlarged systems and $x\perp u$, $y\perp v$ with $x$ real, expand
\[
 M p_W\left(u+\frac{x}{\sqrt{m_A}},v+\frac{y}{\sqrt{m_B}}\right)
 =w+L_1+H_2+C_3+Q_4,
\]
in homogeneous terms of increasing degree. Using $|Q_4|\le2\norm x^2\norm y^2$ and nonnegativity along lines through the origin, we find that the corrected quadratic form $H_+=H_2+C\sqrt w(\norm x^2+\norm y^2)$ is positive semidefinite and that
\[
 |C_3(x,y)|\le C\,\norm x\norm y\sqrt{H_+(x,y)} .
\]
A factorization argument turns this bound into a pairing of linear and bilinear forms,
\[
 H_+=\sum_h|\ell_h|^2,\qquad
 C_3=2\operatorname{Re}\sum_h\overline{\ell_h}\,q_h,
\]
where the $\ell_h$ are linear forms and the $q_h$ are bilinear forms in the real coordinates with bounded coefficients.

For $m$ remaining copies, take a basis with the reference vector first and let $\Pi_{\rm sym}$ project onto the symmetric subspace. Represent the coordinates by lowering operators on the full tensor power,
\[
 a_i=\sqrt m\,(\ket0\bra i)_1\Pi_{\rm sym},\qquad
 a_i^\dagger a_j=\sum_{s=1}^m(\ket i\bra j)_s\Pi_{\rm sym}\qquad(i,j>0).
\]
Here $a_i$ encodes coherences with the reference vector. The second identity follows by permutation averaging and recovers matrix elements within the excitation subspace. The order of the operators matters. Transposition invariance allows us to replace a single Alice factor $a_i^\dagger$ by $a_i$ under the expectation, even in the presence of an operator on Bob's side. Products of two Alice factors already occur in the required order $a_i^\dagger a_j$. On Bob's side we represent $y$ by lowering operators and $\bar y$ by their adjoints, choosing the $\ell_h$ to involve $y$ but no $\bar y$. For the resulting operator representatives $L_h,Q_h$ of $\ell_h,q_h$, the quadratic and cubic pairings become expectations of $L_h^\dagger L_h$ and $L_h^\dagger Q_h$ in the same positive state.

Write $F=\sum_h\av{L_h^\dagger L_h}_\omega\ge0$. Since each term in $Q_h$ uses one factor from each party, the excitation bounds give $\sum_h\av{Q_h^\dagger Q_h}_\omega\le CD$. Cauchy--Schwarz bounds the cubic contribution by $C\sqrt{FD}$ in absolute value. The cost of correcting the quadratic part is $O(\sqrt{wD})$. The quartic term and the error in replacing the other party's reference projector by the identity in the local quadratic terms are both supported on double excitations, at cost $O(M\gamma)$. Altogether,
\[
 M\Tr(W\rho_\omega)\ge\kappa w+F-C\bigl(\sqrt{wD}+\sqrt{FD}+D\bigr)\ge-C'D.
\]
The last step absorbs the square-root terms into $\kappa w$ and $F$ using the lower bound on $\kappa$. This proves~\eqref{eq:local}. See \full{27}{Eq.~(5.7)}, \full{28}{Section~5.3} and Lemmas~\full{31}{6.2} and~\full{32}{6.3} of~\cite{full}.

\Needspace{5\baselineskip}\subsection{Permutation-invariant PPT extensions in low dimensions}\label{sec:dimsketch}
\lead{The lower bound}
Consider $3\times4$. Reserving a flag for Bob leaves $3\times3$, while reserving a flag for Alice leaves $2\times4$. Both admit PPT entanglement. Reserving flags for both parties leaves only $2\times3$, where every PPT state is separable. Take a $3\times3$ Bose-symmetric PPT extension on $A^{n_a}B$ attaining the lower bound of order $n_a^{-2}$ in Theorem~\ref{thm:bose}. Place $B$ uniformly among Bob's $n_b$ copies and use orthogonal flags elsewhere. As in Section~\ref{sec:flags}, this divides the error by $n_b$, giving order $1/(n_a^2n_b)$. A flag for Alice instead gives order $1/(n_an_b^2)$. In general, each admissible pair $(i,j)\in\mathcal F_{d_A,d_B}$ gives a lower bound of order $n_a^{i-2}n_b^{j-2}$. Maximizing over the admissible pairs gives the lower bound in~\eqref{eq:flags}.

\lead{The upper bound}
The flag constructions suggest that a slower rate on one party requires the entanglement to fit into one fewer local dimension on that party. A decomposition of the partial trace $\mathcal T$ from $n$ copies of a $d$-dimensional system to one copy makes this intuition precise. For sufficiently large $n$ we write $\mathcal T=L+R$. The map $L$ gives the same one-sided approximation rate as for Bose-symmetric extensions. For a permutation-invariant PPT state $X$, possibly with a reference system, $L(X)$ is within $O_d(n^{-2})$ in trace norm of a separable positive operator of the same trace. The remainder $R$ is completely positive, vanishes on Bose-symmetric inputs and admits a Kraus representation in which each operator has rank at most $d-1$. Each Kraus term therefore leaves at most $d-1$ local dimensions, precisely the number left after reserving a flag.

The construction of $L$ uses two groups of copies to select a reference direction and four further groups to supply four conditional output copies concentrated around that direction. PPT ensures positivity of these conditional outputs. A Schur--Weyl analysis allows us to choose the weights of the different symmetry sectors so that subtracting $L$ from the partial trace leaves a completely positive remainder with the required rank bound. See \full{36}{Lemma~7.1} and \full{54}{Appendix~B} of~\cite{full}.

\lead{Four terms}
Applying the decomposition on both sides gives
\[
 \mathcal T_A\mathcal T_B=L_A L_B+R_A L_B+L_A R_B+R_A R_B .
\]
Write $\chi_{ij}=1$ if $(i,j)\in\mathcal F_{d_A,d_B}$ and $\chi_{ij}=0$ otherwise. When $\chi_{11}=1$, Theorem~\ref{thm:perm} already gives the optimal rate. Suppose therefore that $\chi_{11}=0$. Up to constants, the four terms admit separable approximations of the same trace with the following trace-norm errors.
\[
 \begin{array}{@{\hspace{.8em}}c@{\hspace{2em}}c@{\hspace{2em}}c@{\hspace{.8em}}}
 \toprule
     & L_B & R_B\\
 \midrule
 L_A & 1/(n_a^2n_b^2) & \chi_{01}/(n_a^2n_b)\\[2pt]
 R_A & \chi_{10}/(n_an_b^2) & 0\\
 \bottomrule
 \end{array}
\]
A zero entry means that the term is separable. Each Kraus contribution to $R_AR_B$ is PPT across $A:B$ and has local dimensions at most $d_A-1$ and $d_B-1$, where PPT implies separability because $\chi_{11}=0$. The same argument applies to a mixed term whose $\chi_{ij}$ vanishes, since applying $L$ on the other side preserves positivity under transposition of the reference system. In $3\times3$ and $2\times4$ all three terms involving $R$ are separable. In $3\times4$ both mixed terms remain, and in $2\times d_B$ with $d_B\ge5$ only $L_AR_B$ does.

\lead{The term $L_AL_B$}
To see why the one-sided rates multiply, we return to~\eqref{eq:local}. In Section~\ref{sec:flags}, $m_A,m_B$ counted the remaining copies. Here we retain just two of the four conditional output copies of $L$ on each side. The joint state is invariant under the swap of either pair and positive under simultaneous transposition of the second copy of each party. In this positive partial transpose, represent $x_i$ by $\sqrt{m_A}(\ket0\bra i)_1$ and $\bar x_i$ by $\sqrt{m_A}(\ket0\bra i)_2$, and similarly for Bob. Transposing back turns the second operator into an adjoint, and swap invariance identifies the one-copy marginals. This permits the same Cauchy--Schwarz argument with arbitrary scale parameters $m_A,m_B\ge1$.

For the reference directions selected by $L$, integration weighted by the output traces gives
\[
 \E\alpha_A^2=O(n_a^{-4}),\qquad \E\alpha_B^2=O(n_b^{-4}),\qquad
 \E\gamma=O(n_a^{-2}n_b^{-2}).
\]
The outcomes may be correlated. To bound $\E\gamma$, condition first on Bob's outcome and on an excitation of his retained copy. The joint PPT constraints ensure that Alice's input remains PPT. For an input of trace $s$, her contribution is $O(s/n_a^2)$ by Cauchy--Schwarz. The traces integrate to Bob's excitation weight, which is $O(n_b^{-2})$. We can therefore take $m_A=n_a^2$ and $m_B=n_b^2$ in~\eqref{eq:local}. Again $\E D=O(1)$, giving an error of order $1/(n_a^2n_b^2)$. See Lemmas~\full{32}{6.3} and~\full{37}{7.3} of~\cite{full}.

\lead{The mixed terms}
Suppose $\chi_{10}=1$, as in $3\times4$, where reducing Alice's dimension leaves $2\times4$. The rank bound alone no longer guarantees separability of $R_AL_B(X)$. We need a factor $1/n_a$ in addition to the factor $1/n_b^2$ supplied by Bob. A second representation of $R_A$ provides this factor. Within each Schur--Weyl sector, group the columns of the Young diagram by height. A group of $q$ columns of height $j$ gives a Bose-symmetric extension supported on $\Sym^q(\wedge^j A)$ and carries weight $O_{d_A}(q/n_a)$. We cannot assume PPT within this extension on Alice's side. We can, however, perform the covariant measurement of Section~\ref{sec:flags} on Alice's columns and use the conditional outputs of $L_B$ on Bob's side. Positivity under transposition of Bob's second copy suffices for this mixed version of~\eqref{eq:local}. The scales are $m_A=\lceil q/2\rceil$ and $m_B=n_b^2$. Tracing out all but one copy of $A$ in a retained column cannot increase the error. Multiplying by the weight gives
\[
 O\left(\frac q{n_a}\right)O\left(\frac1{q\,n_b^2}\right)
 =O\left(\frac1{n_an_b^2}\right).
\]
The dependence on the number of columns cancels. There are at most $d_A$ different column heights, and averaging over the Schur--Weyl sectors preserves the bound. The remaining contribution has trace $O(1/n_a)$, so Bob's one-sided estimate suffices for it.

Exchanging the parties gives $O(1/(n_a^2n_b))$ for $L_AR_B$. Summing the four bounds gives, up to constants, the largest product permitted by the flag constructions in~\eqref{eq:flags}. For bounded extension size on one side, the corresponding one-sided bounds suffice. See \full{38}{Section~7.5} of~\cite{full}.

\Needspace{5\baselineskip}\section{Further results and extensions}\label{sec:extensions}
This section collects further results. They determine which PPT constraints are responsible for the improved rates (Section~\ref{sec:cut}), treat marginals on several copies (Sections~\ref{sec:larger} and~\ref{sec:pair}) and more than two parties (Section~\ref{sec:multi}), and extend the bounds to constrained de Finetti theorems (Section~\ref{sec:constrained}).

\Needspace{5\baselineskip}\subsection{Which PPT constraints improve the convergence rate?}\label{sec:cut}
For two qutrits with $n$ copies each and $n$ even, consider two PPT constraints, each involving $n$ transposed systems. Imposing PPT across $A^n:B^n$ gives a worst-case error of order $1/n$. Imposing PPT across a bipartition that separates half of each party's copies from the other half gives a worst-case error of order $1/n^4$. Both statements hold under either symmetry assumption.

For Bose-symmetric extensions we determine the optimal rate for every nontrivial bipartition. Impose a single PPT constraint on $s$ copies of $A$ and $t$ copies of $B$. Write $h_m(r)=\max\{1,\min\{r,m-r\}\}$, $h_A=h_{n_a}(s)$ and $h_B=h_{n_b}(t)$. Thus $h_A$ counts the copies of $A$ on the side of the bipartition containing fewer of them, with zero replaced by one, and similarly for $h_B$. Let $K_{s,t}$ be the set of $A_1B_1$ marginals of Bose-symmetric extensions satisfying this PPT constraint. If $\Pdim(d_A,d_B)$ fails, every nontrivial bipartition gives zero error. Suppose now that $\Pdim(d_A,d_B)$ holds. If the bipartition separates copies of at least one subsystem ($0<s<n_a$ or $0<t<n_b$), then
\begin{equation}\label{eq:cut}
 \Delta(K_{s,t})=\Theta\left(\frac1{n_a\,h_A\,n_b\,h_B}\right).
\end{equation}
The constants are independent of $s,t$. For $n_a=n_b=n$, transposing $\lfloor n^\alpha\rfloor$ copies of each subsystem gives the rate $n^{-(2+2\alpha)}$ for each fixed $0\le\alpha<1$. The same lower bound holds even if one extension must satisfy \emph{all} PPT constraints $(s',t')$ with $h_{n_a}(s')\le h_A$ and $h_{n_b}(t')\le h_B$. For the bipartition $A^{n_a}:B^{n_b}$, the optimal rate under either symmetry assumption is $1/(n_an_b)$ if either party is a qubit and $1/\max\{n_a,n_b\}$ otherwise. See \full{5}{Theorem~D}, \full{13}{Theorem~2.3}, \full{23}{Proposition~4.4} and \full{40}{Theorem~8.1} of~\cite{full}.
\begin{center}
\begin{minipage}{\linewidth}
\captionof{table}{Two qutrits with $n$ copies each and Bose symmetry. Only the indicated PPT constraint is imposed. The first row gives the error without PPT.}\label{tab:cuts}
\centering\renewcommand{\arraystretch}{1.25}
\begin{tabular*}{.96\linewidth}{@{\extracolsep{\fill}}lcc@{}}
\toprule
Transposed systems & $(s,t)$ & Worst-case error\\
\midrule
None & $(0,0)$ & $\Theta(n^{-1})$\\
All of Alice's copies & $(n,0)$ & $\Theta(n^{-1})$\\
One copy of each subsystem & $(1,1)$ & $\Theta(n^{-2})$\\
Half of Alice's copies & $(\lfloor n/2\rfloor,0)$ & $\Theta(n^{-3})$\\
Half of each party's copies & $(\lfloor n/2\rfloor,\lfloor n/2\rfloor)$ & $\Theta(n^{-4})$\\
\bottomrule
\end{tabular*}
\end{minipage}
\end{center}
\lead{PPT constraints on copies of one subsystem}
Consider two tests that impose PPT constraints on Alice's copies alone. The first requires positivity under partial transposition on $\lfloor n_a/2\rfloor$ copies of $A$. The second requires it on every subset of Alice's copies, including the full set. Suppose $\Pdim(d_A,d_B)$ holds. For either test, let $K_A$ be the set of admissible $A_1B_1$ marginals under the indicated symmetry. Then
\begin{equation}\label{eq:one-party}
 \Delta(K_A)\asymp
 \begin{cases}
  1/(n_a^2n_b) & \text{under Bose symmetry},\\
  1/(n_an_b) & \text{under permutation invariance if }\Pdim(d_A-1,d_B),\\
  1/(n_a^2n_b) & \text{under permutation invariance otherwise}.
 \end{cases}
\end{equation}
Under permutation invariance, the rate depends only on whether Alice can reserve a flag. For two qutrits and $n_a=n_b=n$, both tests give a worst-case error of order $n^{-3}$ under both symmetry assumptions. In $5\times4$ the optimal rate is $n^{-3}$ under Bose symmetry and $n^{-2}$ under permutation invariance. See \full{40}{Corollary~7.4} of~\cite{full}.

\Needspace{3\baselineskip}\lead{PPT constraints on a bounded number of copies}
What if we impose PPT on every subset of at most $h$ of Alice's copies, with $h$ fixed as the extension sizes grow? Under Bose symmetry, the PPT constraint on a single copy gives a worst-case error of order $1/(n_an_b)$ by~\eqref{eq:cut} when $n_a\ge2$ and $\Pdim(d_A,d_B)$ holds. Under permutation invariance, imposing all these constraints can leave the convergence rate unchanged.

\begin{proposition}[PPT constraints on at most $h$ copies of one subsystem]\label{prop:bounded}
For each fixed integer $h\ge1$ there are local dimensions $d_A,d_B=O(h^2)$ with the following property. Let $K_{\le h}$ be the set of $A_1B_1$ marginals of permutation-invariant extensions $X$ on $A^{n_a}\otimes B^{n_b}$ satisfying
\[
 X^{T_S}\succeq0\qquad\text{for every }S\subseteq\{A_1,\ldots,A_{n_a}\}
 \text{ with }|S|\le h .
\]
Then $\Delta(K_{\le h})=\Theta_h(1/\max\{n_a,n_b\})$ uniformly in $n_a,n_b\ge1$.
\end{proposition}

For $h=1$, dimensions $5\times4$ suffice. Under permutation invariance with $n$ copies per party, imposing PPT on one copy of $A$ gives a worst-case error of order $1/n$. Imposing PPT on $\lfloor n/2\rfloor$ copies of $A$ improves the rate to $1/n^2$ by~\eqref{eq:one-party}. For $h=\Omega(n_a)$, retaining $\min(n_a,2h)$ copies of $A$ and applying~\eqref{eq:one-party} gives the same rate as imposing PPT on every subset of Alice's copies. At fixed dimensions the optimal rate remains open in general for $h\to\infty$ with $h=o(n_a)$. For two qutrits with $n_a=n_b=n$ and $h=\lfloor\sqrt n\rfloor$, for example, the lower bound is of order $n^{-5/2}$, while retaining $2h$ copies of $A$ and applying~\eqref{eq:one-party} gives only $O(n^{-2})$. See \full{43}{Theorem~9.1}~of~\cite{full}.

\Needspace{5\baselineskip}\subsection{Retaining more than one copy of a subsystem}\label{sec:larger}
Retaining just one more copy changes the approximation problem. For example, on $A_1A_2B_1$ we approximate the marginal by a mixture of states $\sigma_A^{\otimes 2}\otimes\tau_B$. Each term uses the \emph{same} state on the two copies of $A$. A fully separable state need not have this form. Let $X$ be an extension on $A^{n_a}\otimes B^{n_b}$. For $1\le k\le n_a$ and $1\le\ell\le n_b$, write $X_{k,\ell}$ for the marginal on the first $k$ copies of $A$ and the first $\ell$ copies of $B$. Define
\begin{equation}\label{eq:larger}
 E_{k,\ell}(X)=\min_\mu
 \left\|X_{k,\ell}-\int\sigma_A^{\otimes k}\otimes\tau_B^{\otimes\ell}
               \,\de\mu(\sigma,\tau)\right\|_1 .
\end{equation}
The probability measure $\mu$ need not be a product measure. For $k=\ell=1$, the de Finetti error $E_{1,1}(X)$ equals the trace-norm distance to $\Sep(A:B)$. For a Bose-symmetric extension, $E_{k,\ell}(X)$ equals the trace-norm distance to the fully separable states on the $k+\ell$ individual systems. Moreover, $\mu$ may be supported on pairs of pure states. This equality follows from trace-norm duality and a product-vector maximization result of H\"ubener et al.~\cite{Hubener}. See \full{48}{Lemma~10.2} of~\cite{full}.

\begin{theorem}[A fixed number of retained copies]\label{thm:large}
Suppose $\Pdim(d_A,d_B)$ and fix $k,\ell\ge1$ with $k+\ell\ge3$. For $n_a=n_b=n\ge\max\{k,\ell\}$, the worst-case error in~\eqref{eq:larger} satisfies
\[
 \max_X E_{k,\ell}(X)=
 \begin{cases}
  \Theta(n^{-4}) & \text{for Bose-symmetric PPT extensions},\\
  \Theta(n^{-1}) & \text{for permutation-invariant PPT extensions}.
 \end{cases}
\]
The same orders hold with the balanced PPT constraint alone. Without PPT constraints the order is $\Theta(n^{-1})$ for either symmetry. Constants may depend on $k,\ell$ and the local dimensions.
\end{theorem}

Under Bose symmetry, the $O(n^{-4})$ upper bound also follows from the hypercube bound of Blomenhofer et al.~\cite[Theorem~2.10]{Blom} by the restriction argument of Section~\ref{sec:sos} (\full{65}{Appendix~C.1} of~\cite{full}). For two qutrits, the worst-case error on $A_1B_1$ is of order $1/n^4$ under both symmetry assumptions with PPT. On $A_1A_2B_1$ it stays of order $1/n^4$ under Bose symmetry but increases to order $1/n$ under permutation invariance. A classical example explains the $1/n$ lower bound under permutation invariance. For even $n$, let Alice's state be the uniform mixture of all bit strings with $n/2$ zeros and $n/2$ ones in the computational basis. Give Bob $n$ copies of a fixed basis state, independent of Alice. Every partial transpose leaves this state unchanged, so all PPT constraints hold. Its error on $A_1B_1$ vanishes, $E_{1,1}(X)=0$, yet $E_{2,1}(X)=1/(n-1)$. Two draws without replacement have negative covariance, whereas mixtures of independent, identically distributed draws have nonnegative covariance~\cite{DF,CKMR}. See \full{5}{Theorem~E} and the example on \full{47}{p.~47} of~\cite{full}.

\Needspace{3\baselineskip}\lead{A growing number of retained copies}
How many copies can we retain while still guaranteeing that the de Finetti error tends to zero? Under permutation invariance the answer is the same for every choice of PPT constraints.

\begin{proposition}[Bounds uniform in $k$ and $\ell$]\label{prop:growing}
Let $1\le k\le n_a$, $1\le\ell\le n_b$ and $k+\ell\ge3$. For permutation-invariant extensions subject to any family of PPT constraints, including the empty family,
\begin{equation}\label{eq:growing}
 \max_X E_{k,\ell}(X)\asymp
 \frac{k-1}{n_a}+\frac{\ell-1}{n_b}.
\end{equation}
The constants depend only on $d_A,d_B$. The same estimate holds under Bose symmetry without PPT constraints or with PPT imposed only across $A^{n_a}:B^{n_b}$.
\end{proposition}
For $n_a=n_b=n$ the worst-case error in~\eqref{eq:growing} tends to zero precisely when $k+\ell=o(n)$. This criterion applies even if a permutation-invariant extension must be PPT across every bipartition. For one-sided extensions without PPT constraints, Christandl et al.~\cite[Theorems~II.7$'$ and~II.10]{CKMR} proved an upper bound of order $k/n$ and, for qubits, a lower bound of the same order. See \full{46}{Proposition~10.1}~of~\cite{full}.

\lead{Unequal extension sizes under Bose symmetry}
For fixed $k,\ell$, the convergence rate with PPT can depend on whether we retain a second copy of $A$ or of $B$. Write $\mathbf 1_{\{k\ge2\}}$ for the indicator of $k\ge2$.

\begin{proposition}[Bose-symmetric PPT extensions of unequal sizes]\label{prop:unequal}
Fix $k,\ell\ge1$. For Bose-symmetric extensions with $n_a\ge k$ and $n_b\ge\ell$ copies, impose the balanced PPT constraint or PPT across all bipartitions. Then
\begin{equation}\label{eq:unequal}
 \max_X E_{k,\ell}(X)\le
 C_{k,\ell,d_A,d_B}\max\left\{\frac1{n_a^2n_b^2},
             \frac{\mathbf 1_{\{k\ge2\}}}{n_a^4},
             \frac{\mathbf 1_{\{\ell\ge2\}}}{n_b^4}\right\},
\end{equation}
where the constant depends only on $k,\ell,d_A,d_B$. The order is optimal if $\Pdim(d_A,d_B)$ holds and every subsystem retained at least twice has dimension at least three.
\end{proposition}
The extra dimension condition concerns the matching lower bound for arbitrary $n_a,n_b$. Theorem~\ref{thm:large} has no such restriction when $n_a=n_b$. See \full{48}{Proposition~10.3} and \full{51}{Corollary~10.5} of~\cite{full}.

\begin{center}
\begin{minipage}{\linewidth}
\captionof{table}{Worst-case de Finetti error for two qutrits with Bose symmetry and PPT. The extension has $n_a$ copies of $A$ and $n_b$ copies of $B$.}\label{tab:unequal}
\centering\renewcommand{\arraystretch}{1.34}
\begin{tabular*}{.96\linewidth}{@{\extracolsep{\fill}}lcc@{}}
\toprule
Retained marginal & $2\le n_a\le n_b$ & $n_b=n_a^2$\\
\midrule
$A_1B_1$ & $\Theta(1/(n_a^2n_b^2))$ & $\Theta(n_a^{-6})$\\
$A_1A_2B_1$ & $\Theta(n_a^{-4})$ & $\Theta(n_a^{-4})$\\
$A_1B_1B_2$ & $\Theta(1/(n_a^2n_b^2))$ & $\Theta(n_a^{-6})$\\
$A_1A_2B_1B_2$ & $\Theta(n_a^{-4})$ & $\Theta(n_a^{-4})$\\
\bottomrule
\end{tabular*}
\end{minipage}
\end{center}
When $n_b=n_a^2$, retaining a second copy of $B$ leaves the convergence rate unchanged. Retaining a second copy of $A$ increases the worst-case error from order $n_a^{-6}$ to order $n_a^{-4}$. The latter error can already occur on $A_1A_2$ alone (Corollary~\ref{cor:pair}). For PPT across all bipartitions, Proposition~\ref{prop:multi} below explains the three terms in~\eqref{eq:unequal}. Divide Alice's copies into $k$ groups of nearly equal size and Bob's into $\ell$ such groups. Retain one copy per group. The two smallest groups can come from different parties, both from Alice or both from Bob.

\Needspace{5\baselineskip}\subsection{Multipartite quantum de Finetti theorems}\label{sec:multi}
Consider $m\ge2$ parties $A_i$ of dimensions $d_i$ with $1\le n_1\le\cdots\le n_m$ copies. For $n$ copies per party, Brand\~ao and Christandl~\cite[Corollary~2]{BC} give an $O(n^{-2})$ bound under Bose symmetry and PPT across all bipartitions.

\begin{proposition}[Multipartite Bose-symmetric extensions]\label{prop:multi}
Let $X$ be a state supported on $\bigotimes_{i=1}^m\Sym^{n_i}(A_i)$. Suppose $X^{T_S}\succeq0$ for one set $S$ containing exactly $\lfloor n_i/2\rfloor$ copies of each $A_i$. For the marginal $\rho$ on one copy of each party, there exists a probability measure $\mu$ on tuples of local states such that
\begin{equation}\label{eq:multi}
 \left\|\rho-\int \sigma_1\otimes\cdots\otimes\sigma_m\,
                 \de\mu(\sigma_1,\ldots,\sigma_m)\right\|_1
 \le \frac{C_{d_1,\ldots,d_m}}{n_1^2n_2^2}.
\end{equation}
\end{proposition}
Only the two smallest extension sizes enter. For $n$ copies per party the bound is $O(n^{-4})$, compared with $O(n^{-2})$ in~\cite{BC}. If $\Pdim(d_1,d_2)$ holds, Theorem~\ref{thm:bose} gives a matching lower bound in~\eqref{eq:multi} even with PPT across all bipartitions. See \full{16}{Proposition~3.6} of~\cite{full} for the dependence on the local dimensions.

\subsection{Two-copy marginals of Bose-symmetric states}\label{sec:pair}
The terms $n_a^{-4}$ and $n_b^{-4}$ in~\eqref{eq:unequal} arise already for two copies of a single system.

\begin{corollary}[Two retained copies]\label{cor:pair}
For $n\ge2$, let $Y$ range over states supported on $\Sym^n(\C^d)$ that are PPT across every bipartition. Write $Y_2$ for the two-copy marginal. For fixed $d\ge2$,
\[
 \max_Y\min_\nu\left\|Y_2-\int \sigma^{\otimes2}\,\de\nu(\sigma)\right\|_1
 =
 \begin{cases}
  0 & d=2,\\
  \Theta(n^{-4}) & d\ge3,
 \end{cases}
\]
where $\nu$ ranges over probability measures on $\D(\C^d)$.
\end{corollary}
T\'oth and G\"uhne~\cite{TG} exhibited a Bose-symmetric PPT entangled pair of qutrits. For $d\ge5$ and each $n$, Gulati, Nechita and Park~\cite[Theorem~8.16]{GNP} found entangled pairs admitting such extensions. Corollary~\ref{cor:pair} gives a quantitative lower bound for every $d\ge3$. Britz and Laurent~\cite[Eq.~(31), Theorem~4.1]{Britz} characterized the dual cone at level $t=n-1$ by sums of squares. Combined with the hypercube bound of Blomenhofer et al.~\cite[Theorem~2.10]{Blom}, their characterization also gives the $O(n^{-4})$ upper bound (Appendix~C.1 of the revised full paper). For real density matrices invariant under all permutations of their $2n$ indices, Blomenhofer and Laurent~\cite[Theorem~3.1]{BL} proved an $O(n^{-2})$ bound for fixed marginals using mixtures of real pure tensor powers. Corollary~\ref{cor:pair} allows complex Bose-symmetric PPT states, and the approximating states may also be complex. See Propositions~\full{48}{10.3} and \full{49}{10.4} and the discussion on p.~49 of~\cite{full}.

\Needspace{5\baselineskip}\subsection{Constrained quantum de Finetti theorems}\label{sec:constrained}
Constrained de Finetti theorems impose local conditions on each product in the mixture. Applications include bilinear optimization~\cite{BBFS}, two-player free games with entanglement of fixed dimension~\cite{ZKFB}, polynomial optimization over convex bodies~\cite{ZKSP} and fixed points of quantum channels~\cite{KZ}. In approximate quantum error correction, these conditions ensure that each term describes a physically realizable encoder and decoder~\cite{BBFS,KZ}. For $Z=A,B$, write $Z=Z_{\rm in}\otimes Z_{\rm out}$ and let $\pi_{Z_{\rm in}}$ be the maximally mixed input state. The normalized Choi states of channels from $Z_{\rm in}$ to $Z_{\rm out}$ form the set $\mathcal J_Z=\{x\in\D(Z):\Tr_{Z_{\rm out}}x=\pi_{Z_{\rm in}}\}$.

\begin{corollary}[Quantum channels]\label{cor:channels}
Let $X$ be a Bose-symmetric extension with $n\ge2$ copies of each subsystem satisfying the balanced PPT constraint. Suppose that for $Z=A,B$ and $1\le i\le n$,
\[
 \Tr_{Z_{i,{\rm out}}}X=\pi_{Z_{i,{\rm in}}}\otimes\Tr_{Z_i}X
\]
up to reordering the tensor factors. Then there is a probability measure $\mu$ on $\mathcal J_A\times\mathcal J_B$ such that
\[
 \err\le \frac{C_{d_A,d_B}}{n^4}.
\]
\end{corollary}
The proof retains two copies per side. Proposition~\ref{prop:unequal} approximates $X_{2,2}$ within $O(n^{-4})$ by mixtures of $\sigma^{\otimes2}\otimes\tau^{\otimes2}$. A linear map on two copies per side sends each such term to a multiple of a product of normalized Choi states and, by the constraints on $X$, sends $X_{2,2}$ to $\rho_{AB}$.
\Needspace{3\baselineskip}\lead{Approximate quantum error correction}
For a fixed noisy channel and a fixed logical dimension, let $F_{\rm opt}$ be the highest channel fidelity achievable by an encoder and a decoder. The two-sided Bose-symmetric hierarchy of Ko{\ss}mann and Zeiss~\cite[Eq.~(249)]{KZ} gives SDP upper bounds on $F_{\rm opt}$. At level $n$, the extension has $n$ encoder blocks and $n$ decoder blocks. Each block contains the input and output registers of the corresponding Choi state and an auxiliary register used to purify it. This auxiliary register is part of $Z_{\rm out}$ in Corollary~\ref{cor:channels} and is traced out when evaluating the fidelity. We strengthen the SDP by requiring $X$ to remain positive semidefinite after jointly transposing $\lfloor n/2\rfloor$ encoder blocks and $\lfloor n/2\rfloor$ decoder blocks, including all registers in each selected block. At fixed dimensions, Corollary~\ref{cor:channels} bounds the gap between the resulting SDP value $F_n^{\ppt}$ and the optimal fidelity by
\[
 0\le F_n^{\ppt}-F_{\rm opt}\le \frac{C}{n^4}.
\]

\lead{Local fixed points}
Suppose $\rho_{AB}$ is fixed separately by $\Phi_A\otimes\mathrm{id}$ and $\mathrm{id}\otimes\Phi_B$ for quantum channels $\Phi_A,\Phi_B$. Its trace-norm distance to $\Sep$ is unchanged if one requires $\Phi_A(\sigma_A)=\sigma_A$ and $\Phi_B(\tau_B)=\tau_B$ in every term of the mixture. Indeed, the Ces\`aro means of the powers of $\Phi_Z$ converge to a channel $P_Z$ that projects onto its fixed points~\cite[Proposition~A.1]{KZ}. Applying $P_A\otimes P_B$ to a closest separable state gives a mixture of products of fixed points. It leaves $\rho_{AB}$ unchanged and cannot increase the trace-norm distance. Hence every upper bound on $\dist_1(\rho_{AB},\Sep)$ above, in particular those of Theorems~\ref{thm:bose}--\ref{thm:dim}, carries over unchanged to local fixed-point constraints~\cite{KZ}. See Section~10.4 of the revised full paper for both proofs.

\medskip
\noindent{\small\textit{Acknowledgements.} We thank the \href{https://leanprover-community.github.io/}{Lean community} and the contributors to \href{https://github.com/leanprover-community/mathlib4}{Mathlib} and \href{https://taucetiproject.org}{Tau Ceti} for developing and maintaining open-source tools and libraries for formalizing mathematics.\par}
\smallskip
\noindent{\small\textit{AI statement.} Generative AI assisted in the preparation of this document.\par}
\smallskip
\noindent{\small\textit{Funding.} Both authors acknowledge support from the European Research Council (ERC) and the Deutsche Forschungsgemeinschaft (DFG, German Research Foundation). Funding for this work includes ERC Grant Agreement No.~948139 and DFG support under Germany's Excellence Strategy -- \mbox{EXC~2004/2 -- 390534769 (ML4Q-2)}.\par}
\begingroup
\newcommand{\art}[2]{\href{https://arxiv.org/abs/#1}{#2}}
\newcommand{\journal}[4]{\emph{#1} \textbf{#2}, #3 (#4)}
\renewcommand{\refname}{References}
\linespread{1}\fontsize{9.25}{10.6}\selectfont

\endgroup
\end{document}